# Testing the Proportionality Assumption of an Offset When Exposure Is a Number of Persons: Poisson Regression Controlling for Age and Sex Composition

Eunjeong Song · Sehee Hong

Department of Education, Korea University, Seoul, Republic of Korea

Eunjeong Song, ORCID iD: https://orcid.org/0000-0002-2302-3227
Sehee Hong, ORCID iD: https://orcid.org/0000-0001-5468-8398

**Abstract**

Entering log exposure as an offset in a count regression assumes that the expected count is proportional to exposure, that is, that the coefficient of log exposure, $b_1$, equals 1. When exposure is a number of persons, such as household size, their age and sex composition changes with exposure, so a test that ignores composition may reject proportionality even when it holds. We present a household-total model that estimates $b_1$ with composition controlled, using only household totals and the age and sex of the members. In Monte Carlo simulations with household compositions from the Korea Health Panel and a true $b_1$ of 1, the type I error rate was 19.3–100.0% without composition controls and 4.8–6.1% in the household-total model, but up to 9.6% when individual counts also depended on the other household members (a contextual effect) to the extent estimated from the data. In the 2019–2024 panel data (32,427 household-years), $b_1$ was 0.421 for medical and 0.801 for dental outpatient visits without composition controls, but 0.783 and 0.920 in the household-total model, nearly identical to the estimates from individual counts (0.784 and 0.921). With age and sex composition controlled, expected visits per person were 14% (medical) and 5% (dental) lower when household size doubled. An offset changed the coefficient of total household income from −0.058 to −0.098 for medical visits and from 0.220 to 0.148 for dental visits. Proportionality should therefore be tested with composition controlled before a number of persons is used as an offset.

## 1. Introduction

In the regression analysis of count data, where the dependent variable is the number of times an event occurs, the amount of opportunity for the event to occur is called *exposure*. When exposure differs across units of observation, log exposure is entered with its coefficient fixed at 1, and this term is called an *offset* (Cameron & Trivedi, 2013). Entering an offset assumes that, with the other independent variables held constant, the expected count doubles when exposure doubles (hereafter, the *proportionality assumption*). Exposure is often a number of persons, such as household size or the population of a region.

If an offset is entered when proportionality does not hold, the coefficients of the other independent variables can be biased (for an example with zero-inflated models, see Feng, 2022). The proportionality assumption can be tested by estimating the coefficient of log exposure and comparing it with 1. Osgood and Chambers (2000) compared a model in which the coefficient of log population was fixed at 1 with a model in which it was estimated, and found that per capita juvenile arrests varied with population size for all offenses except homicide and rape. They did not, however, address the possibility that the age and sex composition of the population also varies with its size.

If composition is not controlled, data in which proportionality holds may be judged to violate it. This can happen when household size is the exposure. Consumption expenditure differs by household size (Han & Jei, 2020), and so does health care use, but these differences are confounded with differences in the age and sex of household members. In the Korea Health Panel, medical outpatient visits per person per year were 25.5 in one-person households and 11.5 in four-person households, but the share of persons aged 65 or older also differed sharply, at 66.2% and 2.5%, respectively (Section 4.3). In simulations that used the household compositions of these data, the test without composition controls rejected the proportionality assumption in 19.3–100.0% of samples in which proportionality held, depending on the condition (Section 3.2).

This study presents a method for testing the proportionality assumption that controls for composition using only total counts and the age and sex of the persons, without individual counts. The method is needed for data in which only totals and population composition are known, such as the number of crimes by city district. The model multiplies a sum of group-specific expected counts, the form used in indirect standardization (Breslow & Day, 1975), by a power of the number of persons, and it is estimated with the established method of composite link functions (Thompson & Baker, 1981). Because the Korea Health Panel provides both individual counts and household totals, we can check whether the results obtained from totals alone agree with those obtained from individual counts. Using income as an example, we also examine how much the coefficients of other independent variables change when an offset is entered although proportionality does not hold. The research questions are as follows.

**Research Question 1.** Can the proportionality assumption be tested with composition controlled using only household totals and the age and sex of household members, without individual counts?

**Research Question 2.** How much does the income coefficient change when an offset is entered?

## 2. Testing the Proportionality Assumption With Composition Controlled

### 2.1. The Proportionality Assumption

Taking households as an example, let $T$ be the total count of a household, $N$ the number of its members (household size), and $X_2$, …, $X_k$ the other independent variables. The regression model with a log link is

$$\ln E(T|X) = b_0 + b_1 \ln N + b_2 X_2 + \cdots + b_k X_k \tag{1}$$

In Equation (1), the expected value of $T$ is proportional to $N$ raised to the power $b_1$. With the other independent variables held constant, doubling household size multiplies the expected value of $T$ by $2^{b_1}$. If $b_1 = 1$, this factor is 2 and proportionality holds; if $b_1 = 0.8$, it is only 1.74. That is, when $b_1$ is less than 1, the count per person is lower the more members a household has.

Because an offset fixes $b_1$ at 1, the proportionality assumption is tested through the null hypothesis $H_0$: $b_1 = 1$. We use the Wald test with one degree of freedom, whose statistic is

$$\text{Wald} = \left\{(\hat{b}_1 - 1)/\text{SE}\right\}^2$$

where SE is the standard error of the estimate of $b_1$. The null hypothesis is rejected at the 5% significance level if the 95% confidence interval for $b_1$ does not contain 1.

### 2.2. Two Models That Control for Composition

If the age and sex composition of household members (hereafter, household composition) is not controlled, the test of the proportionality assumption can lead to a wrong conclusion. Suppose that, regardless of household size, an older adult makes 24 visits a year and a younger adult 12. The total count is 24 for a household of one older adult and 48 for a household of four younger adults. Household size is four times as large but the total only twice as large, so $b_1$ is estimated as 0.5 rather than 1 ($4^{0.5} = 2$). The proportionality assumption is rejected even though individual use is unrelated to household size.

We divide household members into $C$ age–sex groups and let $n_c$ be the number of members in group $c$ and $s_c = n_c/N$ their proportion. We call these proportions the *shares*. We test proportionality after a model has controlled for differences in household composition. Which model is used depends on whether individual counts are available.

#### *2.2.1. Person-Level Model: When Individual Counts Are Available*

Let $Y$ be the annual count of an individual. The regression model is

$$\ln E(Y|X) = b_0 + (b_1 - 1) \ln N + b_2 X_2 + \cdots + b_k X_k \tag{2}$$

Here $X_2$ is the independent variable of interest (e.g., income), and $X_3$, …, $X_k$ are the variables that control for composition and any other control variables. Composition is controlled with dummy variables for the person’s own age–sex group and with the shares, which are computed with the person included; one reference group is omitted from each set. Even among persons of the same age and sex, use may differ depending on whom they live with. Such an effect of the composition of a group on its individual members is called a *contextual effect*. If the contextual effect is not controlled, its influence is confounded with $b_1$, so the shares are entered as well. This is the same approach as entering group means along with the individual values in multilevel models (Enders & Tofighi, 2007).

With the other independent variables held constant, the expected count per person is proportional to $N$ raised to the power $(b_1 - 1)$, so the expected value of $T$ is proportional to $N$ raised to the power $b_1$. The hypothesis that the coefficient of $\ln N$ is 0 is therefore equivalent to the proportionality assumption. Because Equation (2) is estimated from individual counts, we call it the *person-level model*.

#### *2.2.2. Household-Total Model: When Only Household Totals Are Available*

When individual counts are not available, we estimate the following model, which sums the expected counts of the household members:

$$E(T|X) = N^{b_1 - 1} \exp(b_2 X_2 + \cdots + b_k X_k) \sum_{c=1}^{C} n_c m_c \tag{3}$$

The parameter $m_c$ is the expected count per person in group $c$ when $N = 1$ and all other independent variables are 0. Because it is estimated from totals, we do not interpret it as the use of individuals. The sum $\sum_c n_c m_c$ has the same form as the expected count in indirect standardization, which multiplies the number of persons in each group by the group-specific rate and adds the products (Breslow & Day, 1975). Because this sum controls for composition, the shares are not included among $X_2$, …, $X_k$. If $b_1 = 1$, the expected total of a household is the sum of the expected counts per person of all its members; if $b_1$ is less than 1, the expected total is smaller than that sum. Because Equation (3) is estimated from household totals, we call it the *household-total model*.

In both Equation (2) and Equation (3), $b_1$ is the value after the model has controlled for differences in household composition. Because the data contain almost no households that differ in size but have the same shares, this value depends on the functional form of the two equations. If there is no contextual effect and the remaining independent variables are household-level variables, Equation (3) is Equation (2) summed within households. If there is a contextual effect, Equation (3) is an approximation to Equation (2); the consequences are examined in Section 3.

Another approach is to enter the shares in Equation (1) as covariates, as has been done in linear regressions of budget shares in household expenditure research (Deaton & Paxson, 1998). However, the expected total is the sum of the expected counts of the members, so its logarithm is not a linear function of the shares. This approach understates the expected total of households in which heavy and light users live together, and because such households have more members, it overestimates $b_1$.

The logarithm of the expected value in Equation (3) is not linear in the parameters either, so the model cannot be estimated with a single Poisson regression. Models like this one, in which the expected value of each observation is the sum of the expected values of several groups, are *composite link function* models (Thompson & Baker, 1981), and maximum likelihood estimates can be obtained by repeating a Poisson regression while updating the values of the independent variables (Appendix 1).

### 2.3. Effect of an Offset on the Coefficients of Other Independent Variables

We call Equation (2) with $b_1$ fixed at 1 the *offset model*, and we denote the coefficient of $X_2$ by $b_2$ in Equation (2) and by $b_2^*$ in the offset model. Because the offset model is Equation (2) with $\ln N$ omitted, the difference between the two coefficients can be approximated as in the case of an omitted variable (Neuhaus & Jewell, 1993):

$$b_2^* - b_2 \approx (b_1 - 1)a_2 \tag{4}$$

Here $a_2$ is the coefficient of $X_2$ in a regression of $\ln N$ on $X_2$ and the remaining independent variables, weighted by the expected counts of the offset model; it represents how strongly $X_2$ is related to household size when the remaining independent variables are controlled. Equation (4) has the same form as the relation in a mediation model by which the difference between the total effect and the direct effect equals the product of two coefficients. The coefficient changes more the farther $b_1$ is from 1 and the more strongly $X_2$ is related to household size; if $a_2$ is close to 0, the coefficient hardly changes when an offset is entered.

Total household income increases with household size, so its $a_2$ is large. For income per person, $a_2$ is close to 0 if income per person is only weakly related to household size. *Equivalized income*, which is total income divided by the square root of household size, lies in between. The value of $b_1$ also depends on how income is entered. Because log total income is the sum of log income per person and $\ln N$, the $b_1$ of the model with total income is the $b_1$ of the model with income per person minus the income coefficient $b_2$.

# 3. Monte Carlo Simulation

## 3.1. Design

We conducted a Monte Carlo simulation, in which the true value of $b_1$ is known, to evaluate whether each model estimates $b_1$ accurately and whether the rejection rate of the null hypothesis $H_0$: $b_1 = 1$ is adequate.

### *3.1.1. Data Generation*

Samples were generated in three steps. First, households were drawn with replacement from the 6,758 households in the 2024 Korea Health Panel. The relationship between household size and household composition is therefore the same as in the real data. Members were divided into 10 groups by crossing five age groups (0–14, 15–34, 35–49, 50–64, and 65 years or older) with sex ($C = 10$). We used fewer groups than in the analysis of the real data ($C = 20$) so that every group would have members even in small samples. Second, the expected count of each member was computed from Equation (2). The coefficients of the shares were 0 except in the conditions with a contextual effect. Third, the expected count was multiplied by random effects of the household and the person, and the count was drawn from a Poisson distribution with this product as its mean. The random effects were drawn from gamma distributions with a mean of 1. As a result, the variance of the counts exceeds their mean (*overdispersion*), and the counts of members of the same household are correlated.

The group-specific expected counts and the variances of the random effects were estimated from the medical and dental outpatient visits in the same data. In the medical outpatient type, visits are frequent and differ widely across groups ($m_c$ = 9.20–31.00 visits; variances of the random effects: 0.25 for households and 0.70 for persons). In the dental outpatient type, visits are infrequent and differ less across groups (1.03–1.92 visits; 0.37 for households and 1.85 for persons).

### *3.1.2. Conditions*

There were 31 conditions, as described below, and 5,000 samples were generated for each.

(1) Composition related to household size: The household compositions of the real data were used without change. With $b_1 = 1$, crossing the number of households (500, 1,000, 3,000) with the type of service (medical outpatient, dental outpatient) gave six conditions; with 3,000 households, crossing $b_1$ values of 0.9 and 0.8 with the type of service gave four more.

(2) Composition unrelated to household size: Members were assigned to the age–sex groups at random. With $b_1 = 1$, crossing the number of households with the type of service gave six conditions.

(3) Contextual effect: The expected counts of members aged 15 or older who live with a member under 15 were multiplied by 1.2, the value estimated from the medical outpatient visits in the same data. With $b_1 = 1$, crossing the number of households with the type of service gave six conditions.

(4) Other forms and sizes of the contextual effect: For the medical outpatient type with 3,000 households, we compared five forms of the contextual effect, including the form in (3). For each form, the size was set to the value estimated from the same data and to twice that value. Excluding the condition that overlaps with (3), there were nine conditions.

### *3.1.3. Estimation and Evaluation Criteria*

In each sample, $b_1$ was estimated in four ways. First, $T$ was regressed on $\ln N$ alone, without composition controls. Second, the shares were entered in Equation (1) as covariates. The third and the fourth were the person-level model (Equation (2)) and the household-total model (Equation (3)). Standard errors were robust to overdispersion and to dependence within households, and the significance level was 5%.

Each model was evaluated by the mean of the $b_1$ estimates and the rejection rate of the null hypothesis. The rejection rate is the type I error rate when $b_1 = 1$ and the power when $b_1$ is less than 1. Following the criterion of Bradley (1978), we considered type I error rates of 2.5–7.5% adequate. When the rejection rate is 5%, its Monte Carlo standard error is 0.3 percentage points. The simulation was run in Python 3.13.

## 3.2. Results

Table 1 shows the results for the conditions in which household composition was the same as in the real data and the true $b_1$ was 1. The model without controls underestimated $b_1$, and its type I error rate was 19.3–100.0%, because older adults, who use more care, live mostly in small households. The error rate increased with the number of households. The regression with the shares as covariates overestimated $b_1$, and for the medical outpatient type its type I error rate exceeded the criterion with 1,000 and 3,000 households (8.1% and 10.2%). The type I error rates of the person-level model and the household-total model were adequate, at 5.0–6.3% and 4.8–6.1%, respectively. Estimation converged in all samples.

**Table 1.** Mean estimate of $b_1$ and type I error rate of the test of $H_0$: $b_1 = 1$ when composition is related to household size

| | | Without controls | | Shares as covariates | | Person-level model | | Household-total model | |
|---|---|---|---|---|---|---|---|---|---|
| Type of service | Households | Mean | Rejected (%) | Mean | Rejected (%) | Mean | Rejected (%) | Mean | Rejected (%) |
| Medical outpatient | 500 | 0.718 | 94.1 | 1.041 | 7.5 | 1.010 | 6.3 | 1.001 | 5.9 |
| | 1,000 | 0.720 | 99.8 | 1.035 | 8.1 | 1.005 | 5.7 | 1.002 | 5.9 |
| | 3,000 | 0.719 | 100.0 | 1.031 | 10.2 | 1.002 | 5.0 | 1.001 | 4.8 |
| Dental outpatient | 500 | 0.876 | 19.3 | 1.041 | 6.4 | 1.020 | 6.0 | 1.002 | 6.1 |
| | 1,000 | 0.877 | 30.3 | 1.023 | 5.5 | 1.009 | 5.2 | 1.000 | 5.0 |
| | 3,000 | 0.876 | 68.9 | 1.013 | 5.5 | 1.003 | 5.3 | 1.000 | 5.4 |

*Note.* Each row summarizes 5,000 samples of the given number of households, with a true $b_1$ of 1 and the household compositions of the panel. Rejected (%) is the share of samples in which $H_0$: $b_1 = 1$ is rejected at the 5% level. Without controls: household totals regressed on $\ln N$. Shares as covariates: household totals regressed on $\ln N$ and the shares of the age–sex groups in the household. Person-level model: Equation (2). Household-total model: Equation (3).

When composition was unrelated to household size, the type I error rate of the model without controls was also adequate, at 4.9–5.6% (Table A1). That is, differences in use between household members are not a problem by themselves; the test result is distorted when composition is related to household size. In the conditions with a contextual effect, the type I error rates of the person-level model and the household-total model were 5.4–6.6%. When the true $b_1$ was 0.9 or 0.8, the mean estimates of the two models differed from the true value by no more than 0.003.

The results changed with the form of the contextual effect (Table A2). When its size was the value estimated from the data, the type I error rate of the person-level model was adequate, at 5.4–7.1%. That of the household-total model was 5.5–5.6% for four of the forms, but it exceeded the criterion, at 9.6%, for the form in which the use of members aged 65 or older depends on the share of members under 65 in the household (bias −0.03). When the size was doubled, the type I error rates of the two models were at most 12.0% and 19.9%, respectively.

# 4. Real Data Analysis: The Korea Health Panel

## 4.1. Data and Variables

The Korea Health Panel provides both the number of visits of each individual and the composition of each household. Results estimated from household totals alone can therefore be compared with results estimated from individual counts. The same data have also been used to compare the quality of life of patients with chronic kidney disease across years (Hwang & Choi, 2026).

We used the 2019–2024 annual data of the second phase (Wave 2) of the Korea Health Panel, version 2.5, released on the panel’s website (Korea Institute for Health and Social Affairs & National Health Insurance Service, 2026a). Variable definitions followed the user guide (Korea Institute for Health and Social Affairs & National Health Insurance Service, 2026b). We call the observation of one household in one year a *household-year* and the observation of one person in one year a *person-year*. To apply the two models to the same sample, we analyzed only household-years with annual data for all members. Of the 37,400 household-years in total, we excluded 322 with no responding member and 4,651 in which some members did not consent to the survey. The analysis sample comprised the remaining 32,427 household-years and 71,207 person-years (19,341 persons). The 2024 data include a refreshment sample added in that year, and 1,855 of its household-years were in the analysis sample. Households that split off belong to their original household, the household first sampled; the analysis sample comprised 8,201 original households.

The Korea Health Panel is conducted with the approval of the research ethics review committee of the Korea Institute for Health and Social Affairs, and its data are provided in de-identified form. The Institutional Review Board of Korea University confirmed that the present study was exempt from review (exemption no. KUIRB-2026-0694-01).

The dependent variables were each person’s annual numbers of medical outpatient visits and dental outpatient visits; the household total is the sum of the visits of the household members. We applied the same analysis to the number of visits for emergency services (hereafter, emergency visits) and report the results in Table A3. Following the user guide, we treated missing visit counts as no use and set them to 0. For household size, we used the total number of household members recorded in the data. Age was divided into 10 groups (0–4, 5–14, 15–24, …, 75–84, and 85 years or older) and crossed with sex to form 20 groups ($C = 20$). Dummy variables for year were entered in all models.

Three measures of income were used, each entered in logarithms: annual total household income (in units of 10,000 Korean won), equivalized income (total income divided by the square root of household size), and income per person (total income divided by household size). The models with income excluded 107 household-years (255 person-years, 0.4%) in which total income was 0 or less or was not reported. In one of the sensitivity analyses, we additionally controlled for the person’s own health status (presence of a chronic disease, presence of a disability) and type of health coverage (employee or regional health insurance, Medical Aid, etc.); missing values for chronic disease were kept as a separate category.

## 4.2. Estimation

The regression models were estimated in Mplus 9.1 (Muthén & Muthén, 1998–2017) by maximizing the Poisson likelihood function. Equation (3) was estimated by running five Poisson regressions in succession, following the procedure in Appendix 1. In the Poisson regressions for medical outpatient visits, each zero count was entered as six zero counts with $\ln(1/6)$ added as an offset (for household totals, 12 with $\ln(1/12)$); this leaves the likelihood unchanged, but without it the Mplus estimates deviated from the maximum likelihood estimates. The variance of the visit counts is larger than their mean, but if the model for the expected value is correct, the estimator of the regression coefficients is consistent even when the distribution is not Poisson (Gourieroux et al., 1984). Because ignoring overdispersion nevertheless leads to underestimated standard errors (for an example with zero-inflated Poisson models, see Lee & Jung, 2025), we used robust standard errors (ESTIMATOR = MLR). Repeated observations of the same person and members of the same household are not independent. Such dependence can also be handled with random-effects models (e.g., Lee & Jung, 2026), but because our interest is in the coefficients of the expected value, we specified the original household as the cluster and corrected the standard errors for both kinds of dependence (TYPE = COMPLEX; Stapleton et al., 2016). The $a_2$ of Equation (4) and the difference in $b_1$ between the two models were computed in Python. We also conducted eight sensitivity analyses and checked the power form of Equation (2) by adding $(\ln N)^2$ (Appendix 2).

## 4.3. Results

### *4.3.1. Test of the Proportionality Assumption*

Both visits per person and age composition differed by household size (Table 2). Without composition controls, $b_1$ was 0.421 for medical outpatient visits and 0.801 for dental outpatient visits, well below 1 (Table 3). These values are confounded with a difference in composition: older adults, who use more care, live mostly in one-person and two-person households.

**Table 2.** Sample characteristics and annual visits per person by household size

| Household size | Household-years | Person-years | Aged 65+ (%) | Female (%) | Medical outpatient | Dental outpatient |
|---|---|---|---|---|---|---|
| 1 | 9,647 | 9,647 | 66.2 | 69.3 | 25.5 | 1.61 |
| 2 | 13,430 | 26,860 | 65.6 | 51.0 | 22.0 | 1.63 |
| 3 | 4,131 | 12,393 | 16.6 | 49.7 | 13.7 | 1.28 |
| 4 | 4,056 | 16,224 | 2.5 | 49.5 | 11.5 | 1.22 |
| 5+ | 1,163 | 6,083 | 5.9 | 52.7 | 10.9 | 1.33 |
| Total | 32,427 | 71,207 | 37.7 | 53.0 | 17.7 | 1.45 |

*Note.* A household-year (person-year) is one household (person) in one year. Shares and annual visits per person are unweighted statistics over person-years.

The two models that control for composition gave almost the same $b_1$. The $b_1$ estimated with the household-total model and the person-level model was 0.783 and 0.784 for medical outpatient visits and 0.920 and 0.921 for dental outpatient visits. The difference between the two values was −0.001 (95% CI −0.014, 0.011) for medical and −0.001 (95% CI −0.011, 0.009) for dental outpatient visits. With age and sex composition controlled, expected visits per person were 14% (medical) and 5% (dental) lower when household size doubled. For both services, the regression with the shares as covariates gave a larger $b_1$ than the two models, which is consistent with the simulation results.

For medical outpatient visits, $b_1$ was less than 1 in all analyses (Table A3). When health status and health coverage were additionally controlled, it was closer to 1, at 0.901 (95% CI 0.845, 0.958), and the difference when household size doubled was 7%. For dental outpatient visits, $b_1$ was close to 1, at 0.90–0.97, in the two models and the sensitivity analyses. Emergency visits were rare, at 0.108 per person per year, and $b_1$ ranged from 0.75 to 0.95 depending on the analysis, so we draw no conclusion about them.

Figure 1 shows the ratio of expected visits per person by household size, with two-person households as the reference. Medical outpatient visits per person in one-person households were 2.2 times those in four-person households, but 1.3 times when composition was controlled (Table 3). For both services, the 95% confidence intervals of the ratios with composition controlled contained the power curve assumed by Equation (2). When $(\ln N)^2$ was added, the confidence interval of its coefficient contained 0 (Table A3).

**Table 3.** Estimates of $b_1$ and ratio of visits per person for the Korea Health Panel

| Model | Medical outpatient (95% CI) | $p$ | Dental outpatient (95% CI) | $p$ |
| --- | --- | --- | --- | --- |
| *Estimate of* $b_1$ | | | | |
| Without controls | 0.421 (0.386, 0.456) | < .001 | 0.801 (0.756, 0.846) | < .001 |
| Shares as covariates | 0.828 (0.767, 0.888) | < .001 | 0.942 (0.871, 1.014) | .113 |
| Person-level model (Equation (2)) | 0.784 (0.724, 0.845) | < .001 | 0.921 (0.849, 0.993) | .032 |
| Household-total model (Equation (3)) | 0.783 (0.727, 0.839) | < .001 | 0.920 (0.848, 0.991) | .027 |
| Difference: Equation (3) − Equation (2) | −0.001 (−0.014, 0.011) | .822 | −0.001 (−0.011, 0.009) | .800 |
| *Visits per person: ratio of one-person to four-person households* | | | | |
| Without controls | 2.21 (2.08, 2.35) | < .001 | 1.30 (1.20, 1.40) | < .001 |
| Composition controlled | 1.33 (1.21, 1.46) | < .001 | 1.14 (1.02, 1.27) | .020 |

*Note.* Parentheses show 95% confidence intervals; standard errors are corrected for clustering in original households. The four models are those of Table 1 with year added; the person-level model uses 71,207 person-years, the models of household totals 32,427 household-years. $p$ tests $H_0$: $b_1 = 1$, that the difference is 0, or that the ratio is 1. The ratio with composition controlled comes from Equation (2) with an indicator for each household size in place of $\ln N$. A $b_1$ of 0.784 means that expected visits per person are 14% lower when household size doubles and composition is controlled.

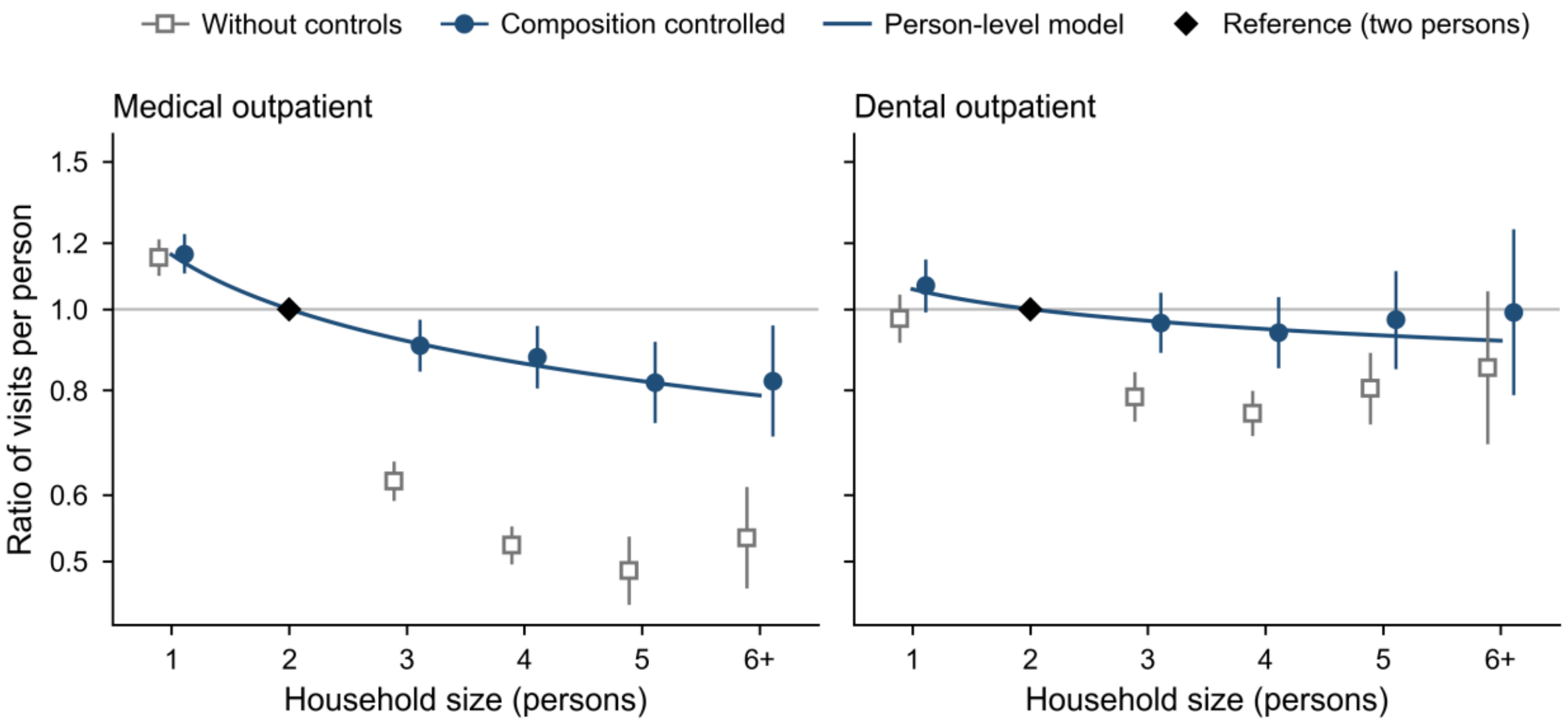

**Figure 1.** Annual visits per person by household size relative to two-person households

*Note.* Points are ratios of expected visits per person with 95% confidence intervals (logarithmic scale); 6+ stands for six or more persons. The curve is $(N/2)^{b_1 - 1}$ with $b_1$ of the person-level model.

### 4.3.2. Offset and the Income Coefficient

Entering an offset changed the coefficient of total household income from −0.058 to −0.098 for medical outpatient visits and from 0.220 to 0.148 for dental outpatient visits (Table 4). This is because the $a_2$ of total income is large, at 0.242 and 0.244. For equivalized income, $a_2$ was 0.139 and 0.140, and the coefficient changed less than for total income. For income per person, $a_2$ was close to 0, at −0.015 and −0.024, and the coefficients differed by no more than 0.003. The values approximated by Equation (4) agreed with the actual differences to within 0.002.

**Table 4.** Income coefficient with $b_1$ estimated and with an offset for the Korea Health Panel

| Service | Income | $b_1$ | $b_2$ (95% CI) | $b_2^*$ (95% CI) | $b_2^* - b_2$ | $a_2$ | $(b_1 - 1)a_2$ |
| --- | --- | --- | --- | --- | --- | --- | --- |
| Medical outpatient | Total | 0.840 | −0.058 (−0.094, −0.023) | −0.098 (−0.130, −0.066) | −0.039 | 0.242 | −0.039 |
| | Equivalized | 0.810 | −0.058 (−0.094, −0.023) | −0.085 (−0.120, −0.050) | −0.027 | 0.139 | −0.026 |
| | Per person | 0.781 | −0.058 (−0.094, −0.023) | −0.055 (−0.091, −0.019) | 0.003 | −0.015 | 0.003 |
| Dental outpatient | Total | 0.713 | 0.220 (0.178, 0.262) | 0.148 (0.111, 0.185) | −0.072 | 0.244 | −0.070 |
| | Equivalized | 0.823 | 0.220 (0.178, 0.262) | 0.195 (0.154, 0.236) | −0.025 | 0.140 | −0.025 |
| | Per person | 0.933 | 0.220 (0.178, 0.262) | 0.222 (0.179, 0.264) | 0.002 | −0.024 | 0.002 |

*Note.* $b_2$ is the coefficient of log household income in the person-level model, and $b_2^*$ the same coefficient with $b_1$ fixed at 1; $(b_1 - 1)a_2$ is the approximation of Equation (4). Equivalized income is total income divided by the square root of household size. Differences are computed before rounding. Parentheses show 95% confidence intervals. The models use 70,952 person-years with a positive household income.

The value of $b_1$ also depended on how income was entered. For dental outpatient visits, $b_1$ was 0.713 with total income and 0.933 with income per person. This is because, at the same total income, households with more members have less income per person, and persons with lower income make fewer dental outpatient visits.

## 5. Discussion and Conclusion

Household totals and the age and sex of household members alone yielded almost the same $b_1$ as individual counts. When a number of persons is used as exposure, we suggest the following steps. First, judge on theoretical grounds whether the exposure represents the opportunity for the event to occur. Second, enter log exposure as an independent variable, control for composition, and obtain $b_1$ and its 95% confidence interval. Use Equation (2) if individual counts are available and Equation (3) if only totals are available. Third, if there is no theoretical basis for an offset or if the confidence interval does not contain 1, base the interpretation on the model in which $b_1$ is estimated. Because a confidence interval that contains 1 does not prove proportionality, report the estimate of $b_1$ and its confidence interval whenever an offset is used. If the independent variable of interest increases with the number of persons, as total household income does, also use Equation (4) to check how much its coefficient changes.

In the Korea Health Panel, medical outpatient visits per person were lower in households with more members even after age and sex composition was controlled. This result is in the same direction as findings that children who live with many other children or with adults other than their parents use less ambulatory care (Chen & Escarce, 2006) and that older people in larger households make fewer outpatient visits (Le et al., 2021). When health status and health coverage were additionally controlled, the difference when household size doubled fell to 7%, so part of this difference is explained by differences in the health status and health coverage of household members.

This study has the following limitations. First, because composition was controlled by age and sex, differences in composition that were not controlled, such as health status, remain in $b_1$. Second, the $b_1$ of the household-total model can be biased depending on the form of the contextual effect. With contextual effects of the size estimated from the data, the absolute bias was at most 0.03, so when $b_1$ is close to 1, the result should also be checked with individual-level data. Third, the visit counts were reported by one respondent on behalf of the household, so if omissions are more frequent in households with more members, $b_1$ is underestimated. The missing values that were set to 0 may also include refusals to answer. Fourth, we analyzed only households in which all members consented (87.5% of the responding household-years), and the enumeration districts from which households were sampled are not in the public data and could not be reflected in the standard errors.

The same problem arises when exposure is the number of students in a class or the population of a region, if the composition of the persons differs with their number. Further research is needed to apply the method of this study to such data.

## Appendix 1. Estimation of the Household-Total Model and Mplus Input

With the first group as the reference, let $g_c = \ln(m_c/m_1)$, so that $g_1 = 0$. Equation (3) then becomes

$$\ln E(T|X) = \ln m_1 + b_1 \ln N + b_2 X_2 + \cdots + b_k X_k + \ln \sum_{c=1}^{C} s_c \exp(g_c)$$

A first-order approximation of the last term at the current values $\tilde{g}_c$ of $g_c$ is linear in $g_c$:

$$\ln \sum_{c} s_c \exp(g_c) \approx \sum_{c=2}^{C} w_c g_c + \left\{ \ln \sum_{c} s_c \exp(\tilde{g}_c) - \sum_{c=2}^{C} w_c \tilde{g}_c \right\}, \qquad w_c = \frac{s_c \exp(\tilde{g}_c)}{\sum_j s_j \exp(\tilde{g}_j)}$$

Equation (3) is therefore estimated by the following procedure. First, set all $\tilde{g}_c$ to 0. Then $w_c = s_c$ and the value in braces is 0, so the first regression is Equation (1) with the shares entered as covariates. Second, use the coefficients of the shares from the first regression as $\tilde{g}_c$ to compute $w_c$ and the value in braces, and regress $T$ on $\ln N$, $w_2, \ldots, w_C$, and $X_2, \ldots, X_k$ with the value in braces as an offset. Third, repeat the second step with the coefficients of $w_c$ as the new $\tilde{g}_c$, and stop when the coefficients no longer change. The estimates at this point are the maximum likelihood estimates of Equation (3) (Thompson & Baker, 1981), and the standard errors are the robust standard errors of the last regression. In this study, five regressions were run, and the coefficients of the fifth differed from those of the fourth by no more than 0.001.

The input below is for one iteration with three groups. `s1-s3` are the shares, and `yr20-yr24` are the dummy variables for year. The values 0.120 and 1.275 are the coefficients of `w2` and `w3` taken from the output of the preceding regression, and 1.127 and 3.579 are exp(0.120) and exp(1.275).

```
VARIABLE:
  NAMES ARE hid total lnn s1-s3 yr20-yr24;
  USEVARIABLES ARE total lnn yr20-yr24 w2 w3 off;
  COUNT ARE total;
  CLUSTER IS hid;
DEFINE:
  den = s1 + s2*1.127 + s3*3.579;
  w2 = s2*1.127/den;
  w3 = s3*3.579/den;
  off = LOG(den) - w2*0.120 - w3*1.275;
ANALYSIS:
  TYPE = COMPLEX;
  ESTIMATOR = MLR;
MODEL:
  total ON off@1;
  total ON lnn (b1);
  total ON w2 w3 yr20-yr24;
MODEL TEST:
  0 = b1 - 1;
```

## Appendix 2. Additional Results

Table A1 shows the results for the simulation conditions that are not in Table 1, and Table A2 shows the results for different forms and sizes of the contextual effect. The forms are distinguished by whose use varies and by what it varies with.

Table A3 shows the sensitivity analyses for the Korea Health Panel. First, the shares were left out and only the person’s own age and sex were controlled. If there is no contextual effect, this model corresponds to Equation (3). Second, health status and health coverage were additionally controlled. Third, cross-sectional weights for household members were applied. Fourth, only household-years in which no member lived apart, died, or moved out to form another household in that year were analyzed. Fifth, one-person households were excluded. Sixth, the sample added in 2024 was excluded. Seventh, age was divided into five groups, as in the simulation. Eighth, negative binomial regression was used in place of Poisson regression. The last row is the coefficient of $(\ln N)^2$ added to Equation (2).

**Table A1.** Mean estimate of $b_1$ and rejection rate of $H_0$: $b_1 = 1$ in the other conditions of the simulation

| | | | Without controls | | Person-level model | | Household-total model | |
|---|---|---|---|---|---|---|---|---|
| Condition | Type of service | Households | Mean | Rejected (%) | Mean | Rejected (%) | Mean | Rejected (%) |
| Composition unrelated to size | Medical outpatient | 500 | 0.997 | 5.3 | 1.000 | 5.9 | 0.997 | 5.8 |
| | | 1,000 | 1.001 | 5.0 | 1.002 | 5.3 | 1.000 | 5.4 |
| | | 3,000 | 1.000 | 5.4 | 1.000 | 5.5 | 1.000 | 5.5 |
| | Dental outpatient | 500 | 1.000 | 5.6 | 1.006 | 5.9 | 1.000 | 6.0 |
| | | 1,000 | 0.999 | 4.9 | 1.002 | 5.4 | 0.999 | 5.2 |
| | | 3,000 | 0.999 | 5.0 | 1.000 | 4.9 | 0.999 | 4.9 |
| Contextual effect | Medical outpatient | 500 | 0.762 | 84.5 | 1.018 | 6.6 | 1.009 | 6.4 |
| | | 1,000 | 0.763 | 98.3 | 1.013 | 5.8 | 1.009 | 5.9 |
| | | 3,000 | 0.762 | 100.0 | 1.010 | 5.9 | 1.008 | 5.6 |
| | Dental outpatient | 500 | 0.926 | 10.4 | 1.029 | 6.5 | 1.011 | 6.4 |
| | | 1,000 | 0.927 | 14.4 | 1.020 | 6.3 | 1.011 | 5.9 |
| | | 3,000 | 0.926 | 31.0 | 1.013 | 5.6 | 1.010 | 5.4 |
| True $b_1 = 0.9$ | Medical outpatient | 3,000 | 0.625 | 100.0 | 0.901 | 58.6 | 0.900 | 63.1 |
| | Dental outpatient | 3,000 | 0.780 | 99.0 | 0.903 | 27.8 | 0.900 | 29.9 |
| True $b_1 = 0.8$ | Medical outpatient | 3,000 | 0.531 | 100.0 | 0.801 | 98.9 | 0.800 | 99.5 |
| | Dental outpatient | 3,000 | 0.682 | 100.0 | 0.802 | 78.5 | 0.799 | 81.0 |

*Note.* Each row summarizes 5,000 samples; models are those of Table 1. Composition unrelated to size: the members are assigned to the age–sex groups at random. Contextual effect: composition is that of the panel, and members aged 15 or over who live with a member under 15 have 1.2 times the expected count. The true $b_1$ is 1 in these two conditions; rejected (%) is then the type I error rate, and in the last two conditions the power. In samples of 500 households with a true $b_1$ of 1, the household-total model estimated the expected count of an age–sex group as 0 in up to 6.1% of the samples.

**Table A2.** Mean estimate of $b_1$ and type I error rate under five forms of the contextual effect

| | | Person-level model | | | Household-total model | | |
|---|---|---|---|---|---|---|---|
| Form | Coefficient | Mean | Rejected (%) | Doubled: rejected (%) | Mean | Rejected (%) | Doubled: rejected (%) |
| Aged 15+: living with a member under 15 | 0.18 | 1.010 | 5.9 | 7.2 | 1.008 | 5.6 | 7.0 |
| All members: share of members under 15 | 0.49 | 1.001 | 5.4 | 5.3 | 1.000 | 5.6 | 5.2 |
| Aged 15+: share of members under 15 | 0.49 | 1.004 | 5.5 | 6.2 | 1.003 | 5.6 | 5.9 |
| Under 65: share of members aged 65+ | 0.17 | 1.015 | 6.0 | 9.5 | 1.010 | 5.5 | 7.4 |
| Aged 65+: share of members under 65 | −0.25 | 0.983 | 7.1 | 12.0 | 0.974 | 9.6 | 19.9 |

*Note.* Each row summarizes 5,000 samples of 3,000 households of the medical outpatient type with a true $b_1$ of 1. In each form the log expected count of the members named before the colon rises by the coefficient times the quantity after it. The coefficient is the estimate from the 2024 Korea Health Panel; doubled: twice that coefficient. The first form is the contextual effect of Table A1.

**Table A3.** Estimates of $b_1$ (95% CI) in the sensitivity analyses for the Korea Health Panel

| Analysis | Medical outpatient | Dental outpatient | Emergency |
|---|---|---|---|
| *Models of Table 3* | | | |
| Person-level model (Equation (2)) | 0.784 (0.724, 0.845) | 0.921 (0.849, 0.993) | 0.858 (0.719, 0.997) |
| Household-total model (Equation (3)) | 0.783 (0.727, 0.839) | 0.920 (0.848, 0.991) | 0.864 (0.722, 1.006) |
| *Sensitivity analyses of the person-level model* | | | |
| Own age and sex only | 0.801 (0.753, 0.849) | 0.935 (0.876, 0.994) | 0.950 (0.833, 1.067) |
| Health status and coverage added | 0.901 (0.845, 0.958) | 0.928 (0.853, 1.003) | 0.914 (0.777, 1.052) |
| Cross-sectional weights | 0.789 (0.712, 0.866) | 0.949 (0.861, 1.037) | 0.748 (0.616, 0.880) |
| All members living together | 0.800 (0.739, 0.862) | 0.955 (0.880, 1.030) | 0.772 (0.629, 0.915) |
| One-person households excluded | 0.802 (0.691, 0.914) | 0.966 (0.824, 1.107) | 0.838 (0.583, 1.092) |
| 2024 refreshment sample excluded | 0.785 (0.721, 0.848) | 0.934 (0.858, 1.009) | 0.846 (0.701, 0.991) |
| Five age groups | 0.751 (0.694, 0.808) | 0.945 (0.879, 1.012) | 0.859 (0.729, 0.989) |
| Negative binomial regression | 0.785 (0.721, 0.849) | 0.900 (0.824, 0.975) | 0.853 (0.728, 0.978) |
| *Coefficient of a term added to the person-level model* | | | |
| $(\ln N)^2$ | 0.021 (−0.056, 0.098) | 0.043 (−0.062, 0.148) | −0.035 (−0.249, 0.178) |

*Note.* Year is controlled in all models; standard errors are corrected for clustering in original households. Own age and sex only: the shares of the household members are left out of Equation (2). Health status and coverage added: chronic disease, disability and type of health coverage of the person. Weights are the original-sample weights for 2019–2023 and the integrated-sample weights for 2024. The person-level models use 71,207 person-years, except all members living together (66,375), one-person households excluded (61,560) and 2024 refreshment sample excluded (67,293). The average is 0.108 emergency visits per person and year.

## Declarations

**Conflict of interest.** The authors declare that they have no conflict of interest related to this study.

**Data and code availability.** The data used in this study can be downloaded from the Korea Health Panel website (https://www.khp.re.kr). Because they are individual-level data, the authors do not provide them separately. The analysis package is available from the first author on request.

**Use of generative AI.** During preparation of this work, the authors used DeepL to translate the initial draft and improve English readability, and OpenAI Codex to assist with refinement and error checking of the research code. The authors reviewed and edited all outputs and take full responsibility for the final manuscript and research code.